\documentclass[11pt]{article}

\usepackage[final]{acl}

\usepackage{times}
\usepackage{latexsym}
\usepackage[table]{xcolor}

\usepackage[T1]{fontenc}

\usepackage[utf8]{inputenc}

\usepackage{microtype}

\usepackage{inconsolata}

\usepackage{graphicx}

\usepackage{todonotes}

\usepackage{cleveref}
\crefname{section}{s}{ss}
\crefname{section}{s}{ss}
\crefname{table}{Table}{Tables}
\crefname{figure}{Fig.}{Figs.}
\crefname{algorithm}{Alg.}{}
\crefname{ALC@unique}{Line}{Lines}
\crefname{equation}{Eq.}{Eqns.}
\crefname{appendix}{Appendix}{}

\title{Classifying Reasoning Motivations in Conversational Settings}

\author{  Neeley Pate\textsuperscript{1}, 
  Adiba Mahbub Proma\textsuperscript{1}, \\ \AND
  Kushal Gangaraju\textsuperscript{1}, 
  Nicolas-Raul Nita\textsuperscript{1}, 
  William Hager\textsuperscript{1}, \\ \AND
  Francis Ferraro\textsuperscript{3},
  Daniel C. Molden\textsuperscript{2}, 
  James N. Druckman\textsuperscript{1}, 
  Ehsan Hoque\textsuperscript{1} \\[0.5em]
  \textsuperscript{1}University of Rochester \quad
  \textsuperscript{2}Northwestern University \quad
  \textsuperscript{3}University of Maryland, Baltimore County \\
\small{
   \textbf{Correspondence:} \href{mailto:npate@ur.rochester.edu}{npate@ur.rochester.edu}
 }
}

\begin{document}
\maketitle
\begin{abstract}

In this paper, we consider the challenging problem of characterizing reasoning patterns of argumentation within extended, multi-user communications. Our work draws from classical psychology understandings of ``motivated reasoning'' to classify reasoning patterns in conversation, a critical dimension for determining whether arguments are persuasive. We first create a schema for distinguishing between open-minded reasoning (accuracy) or defensive reasoning (directional), label conversations on r/ChangeMyView based on the schema, and measure the relationship between accuracy signals and awarded ``deltas''. We then benchmark several proprietary models and fine-tuned open-source models for schema annotation compared to the annotator gold standard. We highlight dimensions where models tend to fail at classification and provide a competitive, smaller open-source model. This work contributes to the NLP community by predicting reasoning motivations from text-based conversations, allowing for more nuanced understandings of persuasive communication and extending inference that can be made about user's cognitive states in disagreements. 
\end{abstract}



\section{Introduction}

\begin{figure*}
    \centering
    \includegraphics[width=0.99\linewidth]{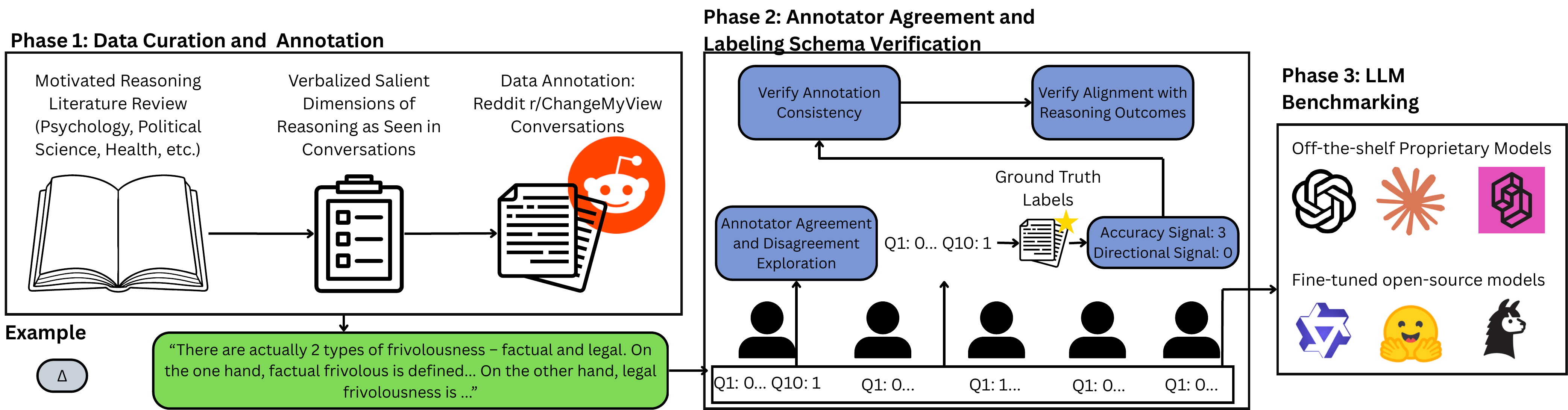}
    \caption{Process of the Framework. In Phase 1, an annotation schema is derived based on literature and iteratively refined with annotators until 1001 samples from Reddit r/ChangeMyView are completed. In Phase 2, we report annotator agreement and exploration of disagreements, and confirm expected trends of our aggregated signals. In Phase 3, we benchmark several proprietary LLMs in this classification task. We also fine-tune open-source models, achieving competitive performance with larger proprietary models. Response is an example based on a real item from our dataset.}
    \label{fig:workflow}
    \vspace{-1em}
\end{figure*}



Humans often enter into debates or conversations in topics where they disagree with others. At surface level, arguments may seem strong or convincing. However, an individual's internal reasoning and motivation can skew how this information is received. While one individual may be open to acknowledging other perspectives and providing an even-handed discussion, another may simply reject information (and work hard to do so) because of prior beliefs they hold about a topic \cite{Kunda_1990, Molden_Bayes_Druckman_2022}. A person's hidden motivation, to be accurate or to protect prior perspectives, shapes opinions and beliefs \cite{Bolsen_Druckman_Cook_2014, Bolsen_Druckman_2015, Druckman_Peterson_Slothuus_2013, Mullinix_2016, Kahan_Peters_Dawson_Slovic_2013} and drives future turns in the dialogue. These internal processes of reasoning are critical for understanding conversational dynamics and belief outcomes, yet are rarely explicitly verbalized. Determining a person's reasoning motivations within conversations is critical for interpreting measures such as message persuasiveness and remains an open problem in natural language processing for both identification and classification.

We extend prior works in NLP of large-scale online social interactions \cite{Camacho-Collados_Rezaee_Riahi_Ushio_Loureiro_Antypas_Boisson_Espinosa-Anke_Liu_Martínez-Cámara_etal._2022, Yin_Song_Yang_Li_2022}, particularly understanding online disagreements \cite{Tan_Niculae_Danescu-Niculescu-Mizil_Lee_2016, Santos_Lelkes_Levin_2021, Dusmanu_Cabrio_Villata_2017} to explore reasoning patterns within conversations. We rely on the psychological concept of ``motivated reasoning'' for understanding how a person reasons in conversations about information they may disagree with. In order to do so, we use data from Reddit r/ChangeMyView\footnote{\url{https://www.reddit.com/r/changemyview/}} forum, a platform where individuals engage in arguments with one another, attempting to persuade someone into changing their view. We extend work in online discourse to understand how these features appear in text and how such features can be used, answering the following research questions:


\vspace{-0.5em}
\begin{itemize}
    \item \textbf{RQ1}: How can we distinguish between accuracy and directional motivation in a quantitative way from text conversations?
    \vspace{-0.5em}
    \item \textbf{RQ2}: How well do large language models (LLMs) label conversations for attributes of motivation?
\end{itemize}
\vspace{-0.5em}


To answer these questions, we first developed a novel schema for annotating different attributes of motivation in conversational settings. We then label Reddit data for these attributes and validate the signals against reported ``deltas'', or opinion changes by the poster of the original view. Finally, we benchmark off-the-shelf LLMs and fine-tune open-source models on their annotation ability. Our contributions are the following:


\vspace{-0.5em}
\begin{itemize}
    \item Annotation code book for labeling attributes of motivation, rooted in literature, and achieving moderate to high annotator agreement, and validated against signals of opinion change within the forum.
    
    \vspace{-0.5em}
    \item Exploration of fine-tuned models, with top-performing being competitive with proprietary models, and a Mixture of Experts approach that outperforms individual models.
\end{itemize}
\vspace{-0.5em}

This work contributes to the computer science community in several ways. First, this introduces a new form of understanding conversational dynamics, introducing new dimensions to extract from such conversations, furthering NLP explorations. Second, we validate the signals of motivation against realized outcomes of discussions, showing the questions can help distinguish accuracy reasoning from directional reasoning. Third, we showcase how LLMs struggle with nuanced understandings of motivation, and how fine-tuning can help improve performance on weaker questions. Ultimately, this work may contribute to analysis and understanding of online dialogues through providing a new dimension of conversational dynamics to consider.


\section{Related Works}


Below, we outline the theoretical framework of motivated reasoning, discuss prior explorations of Reddit for natural language processing, and methods for text classification using language models.

\subsection{Motivated Reasoning}
\label{sec:motivated-reasoning}

Motivated reasoning emphasizes two main avenues of reaching conclusions: pursuing a specific desired conclusion (a directional goal) or pursuing the most generally accurate conclusion possible (a non-directional goal).  When considering directional motivated reasoning, it is thought to be enabled by three main processes: confirmation bias, prior attitude effect, and disconfirmation bias \cite{Taber_Lodge_2006, Druckman_McGrath_2019}. Confirmation bias is defined as the tendency to seek out information that supports a given world-view rather than information that goes against that view \cite{Taber_Lodge_2006}. Prior attitude effect describes the tendency to view contradictory information as weaker because of prior beliefs \cite{Druckman_McGrath_2019}. Disconfirmation bias refers to the tendency to effortfully counterargue new information or view opposing information with more scrutiny \cite{Druckman_McGrath_2019}. Each of these can affect message processing and cause the rejection of new information. 

Departing from directional reasoning, accuracy reasoning entails evaluating information by the quality of arguments laid out and updating beliefs based on those arguments \cite{Druckman_McGrath_2019}. Accuracy goals can manifest as pursuing more ``complex'' arguments, bringing in more perspectives and connecting those perspectives before making a final judgment \cite{Kunda_1990}. Connections can improve overall accuracy of predictions based on reasoning \cite{Tetlock_Kim_1987}. While prior work has attempted to automate assessments of complexity, this work can still be improved \cite{Conway_Conway_Gornick_Houck_2014}. 


The effect of motivations is not restricted to certain topics, but historically spans several domains: politics \cite{Druckman_McGrath_2019, Bolsen_Druckman_2015, Bolsen_Druckman_Cook_2014, Druckman_Peterson_Slothuus_2013, Kahan_Peters_Dawson_Slovic_2013}, healthcare \cite{Ditto_Jemmott_Darley_1988, Jemmott_Ditto_Croyle_1986, Oster_Shoulson_Dorsey_2013}, and legal matters \cite{Cho_Hoyle_Hermstrüwer_2025}. Prior works in motivated reasoning have focused both on static information \cite{Druckman_McGrath_2019, Kahan_Peters_Dawson_Slovic_2013} and conversational settings \cite{Druckman_Levendusky_McLain_2018, Klar_2014}, where individuals are receiving new information directly from another individual and may have the opportunity to respond. 



\subsection{Reddit and Natural Language Processing}

Reddit, a public platform where individuals can engage with others about various topics, is well-explored as a research tool. It has been used to understand human phenomena, such as identifying COVID-19 cases \cite{Guo_Ma_Eworuke_Khashei_Song_Zhao_Jin_2023}, mental health distinctions \cite{Kim_Cha_Kim_Park_2023}, and stress \cite{Turcan_McKeown_2019}. ChangeMyView serves as a forum for individuals to post perspectives they have on any topic and discuss them with others they disagree with. ChangeMyView has received increased research attention because of the interesting conversational dynamics it provides. These works focus on understanding persuasion or dialogue structures \cite{Ji_Wei_Hu_Liu_Zhang_Huang_2018, Chakrabarty_Hidey_Muresan_McKeown_Hwang_2019, Hidey_Musi_Hwang_Muresan_McKeown_2017, Mirzakhmedova_Kiesel_AlKhatib_Stein_2023, Tan_Niculae_Danescu-Niculescu-Mizil_Lee_2016} but without focusing on the role of the individual's processing in these arguments. We extend these works by using conversational dynamics to understand the reasoning pattern of those in conversation.

\subsection{Text Classification with Language Models}

Since the advent of the transformer \cite{Vaswani_Shazeer_Parmar_Uszkoreit_Jones_Gomez_Kaiser_Polosukhin_2017}, models including BERT \cite{Devlin_Chang_Lee_Toutanova_2019} and Generative Pre-trained Transformer (GPT) based models, such as LLMs, have been adapted for text classification tasks. BERT and variants have been used for domain or topic classification \cite{Ma_Xu_Wang_Nallapati_Xiang_2019, Grootendorst_2022}, emotion classification \cite{Vaidyanathan_VU_Madhavan_2025, AlmanzaGonzalez_Puertas_Martinez-Santos_2025}, and legal matters \cite{Limsopatham_2021, Vatsal_Meyers_Ortega_2023}. Similarly, LLMs have also been used in a variety of text classification tasks. Fitting LLMs for text classification tasks often relies on workflows or pipelines \cite{Pangakis_Wolken_2024, Sun_Li_Li_Wu_Guo_Zhang_Wang_2023, Du_Yuan_Feng_Liu_Kou_Yang_2025} and has been explored in domains including fake news detection \cite{Hu_Hu_Zhang_2025}, media bias \cite{Horych_Mandl_Ruas_Greiner-Petter_Gipp_Aizawa_Spinde_2025}, text topic \cite{Piper_Wu_2025}, and multi-label tasks \cite{Ma_Chochlakis_Pandiyan_Thomason_Narayanan_2025}. We further these works by focusing on the identification of motivations.


\section{Schema Creation, Model Labeling, and Validation}

To determine motivations from conversation statements, we prepared a dataset of Reddit conversations, formulate the annotation schema, and validate the gold standard labels. We then discuss model training for open-source models and explored benchmark proprietary models.


\subsection{Data and Schema Preparation}

We rely on a previously compiled open-source dataset \cite{Tan_Niculae_Danescu-Niculescu-Mizil_Lee_2016}, created before easy access to LLMs for text generation (i.e., all text in this dataset is written by humans). From the original dataset, we extract catalyst posts and the conversations that occurred as a response if they (1) contained at least two speakers, (2) contained at least eight responses, and (3) contained a maximum of twenty replies. Additionally, all replies were checked for profanity using an adapted version of the python ``better\_profanity'' library\footnote{\url{https://pypi.org/project/better-profanity/}} to subset conversations that did not include extremely harsh language (e.g., slurs). Finally, all conversations that relied on a piece of text that had been deleted (denoted by ``[deleted]'') were removed so lost context was not required. 






We created a theory-derived \cite{Taber_Lodge_2006, Druckman_McGrath_2019, Conway_Conway_Gornick_Houck_2014} labeling schema for reasoning attributes as applied to conversations based on definitions of confirmation bias, prior attitude effect, disconfirmation bias, and complexity. The labeling schema went through multiple iterations through annotator discussion before finalizing. Groups of 3-5 annotators were enlisted to answer all schema questions for every response (N=1001) in extracted threads.  The labeling schema is provided in Appendix \ref{appx:schema} and shorthand provided in Table \ref{tab:annotateagree}.




\subsection{Data Annotation}


\begin{table*}[]
\centering
\begin{tabular}{|p{0.45\linewidth}|p{0.07\linewidth}|p{0.1\linewidth}|p{0.1\linewidth}|p{0.2\linewidth}|}
\hline
Question Number and Shorthand & Gwet AC-1 & Randolph's Kappa & \% Total Agreement & \% Majority Agreement (Either 3/4 or 4/5 Agree) \\ \hline
1 (selective referencing)  & 0.689 & 0.555 & 0.603 & 0.8 \\ \hline
2 (outside sources)  & 0.971 & 0.95 & 0.957 & 0.984 \\ \hline
3 (outside sources perspectives)  & 0.958 & 0.925 & 0.934 & 0.967 \\ \hline
4 (multiple sides) & 0.659  & 0.541 & 0.606 & 0.818 \\ \hline
5 (connecting multiple sides)  & 0.707 & 0.58  & 0.64 & 0.851 \\ \hline
6 (evenhanded discussion of multiple sides)  & 0.892 & 0.81 & 0.83 & 0.945 \\ \hline
7 (ignore conversation)  & 0.774 & 0.659 & 0.698 & 0.849 \\ \hline
8  (length of response) & 0.693 & 0.681 & 0.716 & 0.908 \\ \hline
9 (scrutinize prior comments)  & 0.462 & 0.391 & 0.458 & 0.681 \\ \hline
10 (ask clarifying follow ups) & 0.879 & 0.838 & 0.854 & 0.937 \\ \hline
\end{tabular}
\caption{Question Description Shorthand and Annotator Agreement Per Question. Most questions show moderate to high agreement. For all metrics, higher indicates more agreement.}
\label{tab:annotateagree}
\vspace{-1em}
\end{table*}




To assess annotator agreement, we compute Gwet AC-1, averaged over all annotators \cite{Acikgoz_Guo_Dey_Datta_Kim_Tur_Hakkani_Tur_2025}, Randolph's Kappa over all annotators \cite{Acikgoz_Guo_Dey_Datta_Kim_Tur_Hakkani_Tur_2025}, the percentage of total agreement (all annotators select the same) \cite{Barbarestani_Maks_Vossen_2024, Artstein_Poesio_2008}, and the percentage of a \textit{majority} of total agreement (only used for looking at groups with 4 or 5 annotators. In groups of 4, 3 or 4 annotators must agree, and in groups of 5, 4 or 5 annotators must agree). Those results are shown in Table \ref{tab:annotateagree}. 

From this table, we find moderately high (> 0.6 for Gwet AC-1 and > 0.4 for Randolph's Kappa) to high agreement (> 0.8 for Gwet-AC1 and > 0.6 for Randolph's Kappa) \cite{Walsh_Chen_Buhl_Neves_Mitchell_2022, Terkik_Prudhommeaux_OvesdotteAlm_Homan_Franklin_2016, Fleiss_Levin_Paik_2003} across most questions. We find that this largely holds across topics of conversation (see Appendix \ref{appx:annotatorpatterns}). Notably, Q9 has lower agreement, which led to further investigation through annotator interviews and topic-based analysis (see Appendix \ref{appx:annotatorpatterns}). We believe this can be explained because of the unique subjectivity of this question, and low agreement aligns with prior works on subjective tasks related to elements of Q9 (for example, sarcasm \cite{Khodak_Saunshi_Vodrahalli_2018}, sentiment and tone \cite{Baric_Majer_Dukic_Grbešazenzerović_Snajder_2023}, emotions \cite{Demszky_MovshovitAttias_Ko_Cowen_Nemade_Ravi_2020}, and argumentation \cite{RuiDolz_Kikteva_Lawrence_2025}). Thus, while lower than other questions, we believe this agreement is easily explained and supported by prior work in annotation and NLP.

\subsection{Questions to Attributes}
\label{appx:aggregation}

The schema was derived from definitions of accuracy reasoning (complex arguments and multiple perspectives) and directional reasoning (confirmation bias, prior attitude effect, and disconfirmation bias). The schema is comprised of binary questions that relate to these elements as they might emerge in conversations. These questions are then aggregated back into accuracy / directional signals. Accuracy is the sum of all accuracy signals (Equation \ref{eq:acc}) while directional is the sum of all directional subsignals as specified in prior works (Equation \ref{eq:dir}). Accuracy can occur by (1) including a source AND it supports multiple sides (Q2 and Q3), (2) multiple sides are brought in (Q4), (3) those sides are connected (Q5), (4) those sides are discussed evenhandedly (Q6), and (5) the author is asking clarifying questions (Q10). Here, ``\&'' represents both conditions have to be true for that value to be considered a 1, and ``\verb|'|'' represents the logical opposite of that annotated value (0 to 1 and 1 to 0).
\vspace{-1em}
\begin{equation}
    ACC = Q2 \ \& \ Q3' + Q4 + Q5 + Q6 + Q10
    \label{eq:acc}
\end{equation}
\vspace{-1.5em}
\begin{equation}
    DIR = CB + PAE + DB
    \label{eq:dir}
\end{equation}

Directional motivation can occur through confirmation bias (CB), prior attitude effect (PAE), and disconfirmation bias (DB). Confirmation bias can occur through (1) pointing to prior information selectively (Q1) and (2) including one-sided sources (Q2 and Q3) (Equation \ref{eq:cb}). Prior attitude effect occurs through ignoring the conversation and putting minimal effort into responses (e.g., short, Q7 and Q8) (Equation \ref{eq:pae}). Disconfirmation bias occurs through putting effort into responses (e.g., long) and scrutinizing points made by prior comments (Q8 and Q9, Equation \ref{eq:db}). Each of these is rooted in classical definitions of these attributes in psychology.
\vspace{-1em}
\begin{equation}
    CB = Q1 + Q2 \ \& \ Q3
    \label{eq:cb}
\end{equation}
\vspace{-1.5em}
\begin{equation}
    PAE = Q7 \ \& \ Q8'
    \label{eq:pae}
\end{equation}
\vspace{-1.5em}
\begin{equation}
    DB = Q8 \ \& \ Q9
    \label{eq:db}
\end{equation}

From these equations, the ACC signal can take on values of 0 to 5, and the DIR signal can take on values of 0 to 4, making them fall on similar scales (empirically, we find neither signal ever reaches its extreme). Based on these equations, we determine whether an individual is reasoning directionally or with accuracy based on which signal is stronger.

\subsection{Model Training, Validation, and Testing}

We compile a ``gold standard label'' by taking the majority vote of the annotations as done in prior works \cite{Rosenthal_Farra_Nakov_2017, Turcan_McKeown_2019} for automating annotations. These are compiled into the dataset used for training, validation, and testing. Based on the gold standard annotations, we both benchmark various off-the-shelf LLMs as well as fine-tune open-source language models for the task of classification for each question, since the goal is ultimately to determine the model best equipped to classify these attributes. For our fine-tuned models, we split the dataset into 80\% for training, 10\% for validation, and 10\% for testing as done in prior works \cite{Kehl_Elmarakeby_Nishino_VanAllen_Lepisto_Hassett_Johnson_Schrag_2019, Kambhatla_Gautam_Zhang_Liu_Srinivasan_Li_Lease_2026}, where one data point includes both the comment to be labeled and the immediately preceding comment, as early results showed providing full context did not improve results (see Appendix {\ref{appx:llamavariants} and \ref{appx:contextvariation}, Tables \ref{tab:fullllamaablationset} and \ref{tab:gptcontextdiff}). For proprietary and fine-tuned open-source models, we consider the following.

\subsubsection{Proprietary Models}
We first benchmark current proprietary models that are considered generally competitive. We focus on benchmarking GPT-6.1 Terra, Claude Sonnet 5.5, and Jev-1.14.0 (see Appendix Section \ref{appx:params} for parameter information). GPT-6.1 Terra and Claude Sonnet 5.5 represent two models offered by OpenAI \cite{terra} and Anthropic \cite{claudesonnet}, families that have been used before in motivation work \cite{Pate_Proma_He_Druckman_Molden_Ghoshal_Hoque_2026, Dash_Reymond_Spiro_Caliskan_2026, Cho_Hoyle_Hermstrüwer_2025}. Both models have reasoning capabilities (where GPT-6.1 Terra reasoning effort was set to low and Claude 5.5 Sonnet used the default adaptive reasoning effort, with reasoning ablations presented in Table \ref{tab:thinkingablations} in the Appendix) and are given all questions at once to allow for reasoning and correction of questions (e.g., if the model determines the answer to Q3 is true, then it can reason Q2 must also be true). An additional test on Claude Sonnet 5.5 suggested that prompting for each question individually did not always improve performance of the model, and caused more response failures as a result (see Appendix \ref{appx:questionvariation}). While with open-source models we have access directly to token logits, this is not the case with these proprietary models. As such, we prompt these models to ``Answer each of the following questions for `Text' while considering `Context'. The output should take the following format: <Question number>:<probability of question being true between 0 and 1>''. Jev-1.14.0\footnote{\url{https://typesafe.ai/blog/introducing-system-one-models-and-jev}}, a new model specialized in ``system one reasoning'', provides confidence scores for binary question-answering with competitive performance against other models \cite{Deußer_Sparrenberg_Sifa_2026}. Its ``noul'' setting, designed for providing the probability of ``yes'' for a yes/no question, makes it a competitive baseline for this task. Jev is given all questions at once but answers in parallel, so each answer is independent, which is how the model is designed to run. Because Jev inherently provides a probability of a question being true, we prompt Jev to ``Answer the question for `Text' while considering `Context'.''.


\subsubsection{Fine-Tuning Models}

For exploring fine-tuned models, we considered DistilBERT \cite{Sanh_Debut_Chaumond_Wolf_2020}, Qwen3-8B \cite{qwen3technicalreport}, and Llama-3.1-8B-Instruct \cite{Llama31}. The best performing open-source model was Llama-3.1-8B-Instruct; see Appendix Section \ref{appx:finetune} for further details of all tuning explorations. For Llama, we use LoRA \cite{Hu_Shen_Wallis_Allen-Zhu_Li_Wang_Wang_Chen_2021} for optimized training for both models. Our best-performing open-source method fine-tunes Llama-3.1-8B-Instruct, prompting the model to respond with either ``yes'' or ``no'' and taking the softmax between the two logits for those tokens:

\begin{equation}
\sigma(\mathbf{z})_i = \frac{e^{z_i}}{\sum_{j=1}^K e^{z_j}} 
\end{equation}



When fine-tuning Llama, we explored two variations with promising results on the validation set -- training on the full dataset (``Ours'') and training on a pruned version of the dataset (``Ours (Training Subset)''). Given the class imbalance of most questions (see Appendix Table \ref{tab:percentones}), we subset the training data to remove data points that consisted of all 0s (with the exception of Q8, which just determined length of the response). These are the two open-source results we focus on in the main paper.




\subsubsection{Evaluation Metrics}

For evaluating the models after training, we use the validation set. We specifically measure the Area Under the Receiver Operating Characteristic (AUROC) Curve and Area Under the Precision Recall Curve (AURPC) as used in prior works \cite{Wen_Zhou_Mo_Chen_2025, Sharma_Gupta_2026}. We consider the standard cutoff of 0.5 for binary classification as well as the threshold that maximizes F1 scores in the validation set \cite{Lipton_Elkan_Naryanaswamy_2014, Gertner_Henderson_Merkhofer_Marsh_Wellner_Zarrella_2019, Composto_Nichols_Weber_2026}. While thresholds that maximize F1 can improve performance in the short-term, it may lead to potential overfitting \cite{Lipton_Elkan_Naryanaswamy_2014}, so both are explored to determine how performance is affected. We provide the results from the maximized thresholds in Section \ref{sec:modelanalysis} and at the 0.5 threshold in Appendix \ref{appx:benchmarking}. When evaluating these models on the test set, we consider the accuracy, recall, precision, and F1 scores of all models \cite{Rainio_Teuho_Klen_2024}. We run bootstrapping (iterations = 10000) to produce confidence intervals for all measures. All test evaluations were run on the same 10000 bootstrapped samples.

\section{Results and Analysis}

To confirm our annotation schema provides reliable signals of reasoning patterns, we explore the aggregated annotations and their relation to opinion change on Reddit. After validating the presence of meaningful signal distinctions, we discuss the performance of the models considered. 

\subsection{Annotation Validation}

We want to validate that the gold standard annotations relate to different reasoning motivations. Specifically, we focus on distinguishing the accuracy signal from the directional signal. Reddit r/ChangeMyView allows for users to indicate when their mind has been changed through awarding ``deltas'', and the original dataset \cite{Tan_Niculae_Danescu-Niculescu-Mizil_Lee_2016} marks comments as being part of ``successful'' threads that led to a delta. Given our definitions of accuracy (tending towards open-mindedness and understanding) and directional (looking to support a given worldview regardless of evidence), we use the success metric as a proxy for accuracy reasoning being pursued within a conversation. This assumption that conversations that lead to opinion changes will be aligned with accuracy signals is supported by prior works that find balanced arguments can be more persuasive \cite{Lukin_Anand_Walker_Whittaker_2017, OKeefe_1999} and encourage openness \cite{Xu_Petty_2022}. We compute the directional and accuracy reasoning signals for each response (see Equations \ref{eq:acc} and \ref{eq:dir}) and partition them into success / no success groups. We then look at the distribution of accuracy and directional signals under success / no success in order to determine whether accuracy signals are more prevalent when deltas are awarded.


Figure \ref{fig:success} shows the distributions of accuracy and directional readout signals under success and no success conditions. We find accuracy signals are significantly higher in successful threads than unsuccessful threads and accuracy signals are significantly higher than directional signals in successful threads (p \textless 0.01). Although the accuracy signal on average is larger than the directional signal, we find the accuracy signal remains significantly higher in successful conversations after normalization (see Appendix Section \ref{appx:datasetattributes}).

\begin{figure}[ht]
    \centering
    \includegraphics[width=0.95\linewidth]{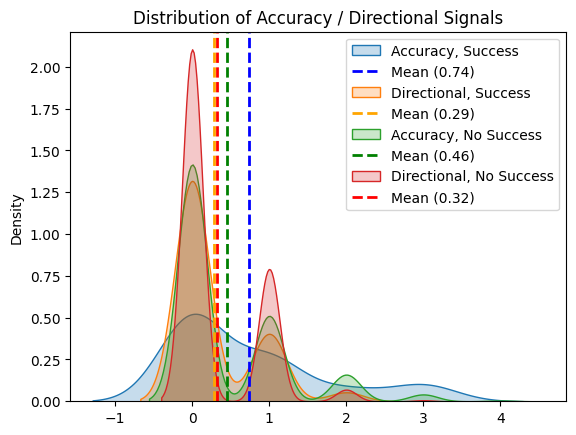}
    \caption{Distributions of Accuracy and Directional Signals Under Success / Lack of Success Conditions. We find that accuracy signals are distinguishable from directional signals when deltas are awarded (a measure of ``success'').}
    \label{fig:success}
\end{figure}


For robustness, we find low prevalence of ``high'' accuracy and directional signals occurring from the same sample (there are zero instances of both accuracy and directional signals equaling 2 or larger). We calculate the correlation between accuracy and directional signals for non-zero cases (where a ``zero'' signal would imply both the accuracy and directional signal are equal to 0), for which there are 547 data points. We find a strong negative correlation of cumulative motivation ($\rho$ = -0.62, p \textless 0.0001), suggesting that they are clearly distinguishable. Additionally, the correlation is not perfect ($\rho$ = -1), which would indicate that both signals capture the same features. This implies that both dimensions of reasoning are needed to describe patterns, as opposed to using one dimension to describe both. As such, our annotation schema captures distinct dimensions of different reasoning patterns.




\subsection{Model Analysis}
\label{sec:modelanalysis}

Given the annotation schema can differentiate aggregated motivation signals, we turn to model performance on individual questions. We average all AUROC values and maximized F1 values (determined by doing a sweep across all probabilistic thresholds the model provided) across all questions. Table \ref{tab:aggres_offshelf} shows those results in the validation set.  We find that the fine-tuned Llama is competitive with the proprietary models under threshold maximization. We additionally find the version of Llama trained on a subset of data is competitive with proprietary models under the standard threshold of 0.5 (see Appendix Table \ref{tab:0.5baseline}). Hence, both variants are considered in the test set analysis.

We report the test set results of the threshold maximization in Table \ref{tab:testsetmax}. Threshold maximization benefits the proprietary models most, consistent with potential overfitting to the validation set (as the proprietary models were not fine-tuned). Training Llama on our full dataset reveals high performance in precision and accuracy but with loss in overall F1. The Llama model trained on a subset of the annotated data appears the most robust, showing competitive performance with proprietary models in most metrics. 

Performance for all models is largely driven by questions that are more ``straight forward'', such as if sources are included, if the statement is long, and if clarifying questions are asked (Q2, Q8, and Q10). All other questions show significantly lower performance, likely due to the lack of surface level cues (for example, whether a response is being even handed (Q3), ignoring the conversation (Q7), or scrutinizing prior comments (Q9)). No model clearly outperforms all other models for every question. While our fine-tuned model shows improvements for Q1, Q4, and Q6, Claude 5.5 Sonnet shows gains over both fine-tuned methods for Q3, Q7, and Q9 (see Appendix Tables \ref{tab:gpttestfull}, \ref{tab:claudetestfull}, \ref{tab:jevtestfull}, \ref{tab:ourstestfull}, and \ref{tab:ourssubsettestfull} for full results). This suggests that certain models may be better equipped to answer certain questions than others.

\begin{table}[ht]
    \centering
    \begin{tabular}{|p{0.4\linewidth}|p{0.25\linewidth}|p{0.25\linewidth}|} \hline 
       \textbf{Model}  & \textbf{Average AUROC} & \textbf{Average Maximized F1} \\ \hline
       GPT-6.1 Terra & \underline{0.881} & 0.621 \\ \hline
       Claude 5.5 Sonnet & 0.88 & \underline{0.672}\\ \hline
       Jev-1.14.0 & 0.87 & 0.628\\ \hline
       Ours & \textbf{0.89}  & \textbf{0.708} \\ \hline
       Ours (Training Subset) & 0.861 & 0.624 \\ \hline
    \end{tabular}
    \caption{Average AUROC and F1 on Validation Set for All Questions. Bold shows top performing model for that metric; underline shows second best performing model.}
    \label{tab:aggres_offshelf}
    \vspace{-0.5em}
\end{table}

To maximize performance, we additionally create a Mixture-of-Experts (MoE) \cite{Shazeer_Mirhoseini_Maziarz_Davis_Le_Hinton_Dean_2017} based on performance on the validation set. The final MOE model utilizes ``Ours'' for Q4 and Q6, ``Ours (Training Subset)'' for Q1, Q8, and Q10, and Jev for Q3 and Q9. For performance ties on individual questions, we default to models by overall performance, assigning Q2 and Q5 to ``Ours'' and Q7 to Claude. Shifting to a MoE approach (Table \ref{tab:testsetmax}) shows improvement in F1, Precision, and Accuracy over all single models. Only recall is hurt by the MoE approach, underperforming all models except ``Ours''.






Using an open-source model such as the one provided here also offers several benefits over proprietary models. Fine-tuning an open-source model can cut time and costs of calling APIs for assessments. Additionally, some conversations for which classifiers of this variety may be extremely private, including medical or personally identifiable information (PII) discussions and conversations involving sensitive issues (such as misinformed beliefs or personal biases), and protecting user data and confidentiality may be critical. As such, using an open-source model which ensures data safety is shown to be a comparable alternative.

\begin{table*}[ht]
    \centering
    \begin{tabular}{|c|c|c|c|c|} \hline
      \textbf{Model}  & \textbf{F1} & \textbf{Precision} & \textbf{Recall} & \textbf{Accuracy}\\ \hline
      GPT-6.1 Terra  & \underline{$0.502 \pm 0.002$} & $0.446 \pm 0.002$ & \underline{$0.685 \pm 0.002$} & $0.849 \pm 0.001$ \\ \hline
      Claude 5.5 Sonnet & $\textbf{0.525} \pm 0.002$ & $0.452 \pm 0.002$ & $\textbf{0.7} \pm 0.002$   & $0.882 \pm 0.001$ \\ \hline
      Jev-1.14.0 & $0.475 \pm 0.002$ & $0.428 \pm 0.002$ & $0.624 \pm 0.002$ & $0.878 \pm 0.001$ \\ \hline
      Ours & $0.451 \pm 0.002$ & $\textbf{0.488} \pm 0.002$ & $0.491 \pm 0.002$ & $\textbf{0.893} \pm 0.001$ \\ \hline
      Ours (Training Subset) & \underline{$0.499 \pm 0.002$} 	 & \underline{$0.478 \pm 0.002$} 	& $0.594 \pm 0.002$ &	 \underline{$0.886 \pm 0.001$} \\ \hline \hline
      Mixture of Experts & 0.53 & 0.573 & 0.589 & 0.906 \\ \hline
    \end{tabular}
    \caption{Average F1, Precision, Recall, and Accuracy on Test Set for All Questions. Bold indicates the top performing model, and underline indicates the second best model. We find fine-tuning Llama on a subset of our training data produces a competitive baseline with proprietary models. Differences in GPT-6.1 Terra and Ours (Training Subset) are insignificant (p = 0.06). Bold indicates the top performing single model and underline indicates the second best single model.}
    \label{tab:testsetmax}
    \vspace{-0.5em}
\end{table*}

\section{Discussion}

In this work, we first create an annotation schema for understanding different facets of motivated reasoning (RQ1). While prior works have touched on components related to motivated reasoning, such as confirmation bias \cite{Ng_Zhou_Carley_2026}, integrative complexity \cite{Conway_Conway_Gornick_Houck_2014}, and argumentative reasoning \cite{RuiDolz_Kikteva_Lawrence_2025}, this work is the first empirical work to create an annotation schema for both avenues of motivated reasoning -- directional and accuracy -- by breaking up each into identifiable components. Motivation in conversations or information processing is a critical factor for persuasion outcomes, and the ability to extract these signals from online communication is important for future analysis of conversational dynamics. These conversational dynamics can extend beyond human-human interactions to human-AI or AI-AI interactions. For example, detecting motivation signals from AI-AI interactions could act as validation that agents are effectively replicating human patterns of reasoning, supporting the use of synthetic datasets. Our work offers both the annotation schema and the annotated dataset as novel contributions to the NLP community.

We evaluate the aggregated annotations of each individual question for reasoning signals. From the human annotations, we find higher accuracy signals are present when deltas are awarded, aligning with foundational definitions of accuracy reasoning. This suggests that these attributes, aligned with the definitions of motivations, can extract motivational signals from conversations. At the same time, we find a large sample of data points with no signal pointing to accuracy or directional motivation. This may reflect that there are other factors at play when a person decides to participate in online discussions, such as a feeling of connection with their community \cite{Luo_Hancock_2020} or other psychological processes \cite{Molden_Higgins_2005} and well-being \cite{Luo_Hancock_2020, Bailey_Matz_Youyou_Iyengar_2020}. While this schema is meant to extract reasoning motivations, it does not generalize to other potentially meaningful signals.}

We additionally benchmark off-the-shelf LLM and fine-tuned models capabilities for annotating these components directly as annotators (RQ2). We find some models perform better than others, but all models have lower performance on questions that require more nuance or understanding beyond surface level identification (identifying if statements are long or have sources compared to if they are discussing issues evenhandedly). This is directly related to studies of LLM Theory of Mind (ToM), or the ability to understand another individual's hidden mental state \cite{Strachan_Albergo_Borghini_Pansardi_Scaliti_Gupta_Saxena_Rufo_Panzeri_Manzi_etal._2024}. Our findings that LLMs struggle to extract mental states from conversations align with prior work of LLM ToM in dynamic environments \cite{Xiao_Wang_Xu_Song_Xu_Cheng_Li_Liu_2025}. However, this work deviates from prior studies of ToM by probing about the \textit{internal reasoning} that leads to other studied attributes such as emotion, beliefs, or intention \cite{Strachan_Albergo_Borghini_Pansardi_Scaliti_Gupta_Saxena_Rufo_Panzeri_Manzi_etal._2024, Xiao_Wang_Xu_Song_Xu_Cheng_Li_Liu_2025}. It is possible that focusing on improving performance on reasoning inference could improve these downstream ToM tasks, though this is not explored directly in this work. This finding also relates to LLM-as-a-judge within complex systems \cite{li-etal-2025-generation} and the potential struggles of judging certain attributes, such as motivation in conversation. This finding suggests caution in integrating LLMs as judges without human validation or for complex reasoning tasks, even with their current enhanced capabilities.

While we find no model clearly outperforms all other models, we do find that our fine-tuned LLM does achieve competitive performance with proprietary models, notably with no reasoning capabilities required, relatively small parameter size (8B), and minimal conversational context required. Additionally, creating a Mixture of Experts model improves most metrics over stand-alone models. Ultimately, these results speak to the ability of LLMs to extract meaningful reasoning signals from conversational text, opening the possibility for nuanced findings of conversational dynamics and persuasion in the future.

\section*{Limitations}
\textbf{Inference about motivations.} Our work relies on annotation of Reddit r/ChangeMyView data where users express their opinions with one another. However, this data lacks a ``ground truth''; we do not know whether these individuals were engaging in directional or accuracy reasoning. Conducting a user study that enforces ground truth by instructing people to engage in accurate reasoning or to defend their current viewpoint and collecting traditional signals of reasoning patterns alongside conversation data would add to the robustness of this work. Furthermore, this work does not account for other potential motivations, such as well-being or other psychological processes. Future work could expand annotation tasks for psychological processes to identify these in conversations.

\textbf{Lack of validation of directional signals.} From the work, we're able to validate that the accuracy signal becomes distinct from the directional signal when success occurs, making this only a partial validation of the schema. We do not have measures that mark directional reasoning or distinguish it from a lack of reasoning signal. While Reddit data inherently lacks this (there is no anti-delta for when users feel more rigid, only a lack of delta which simply implies no mind change), exploring other avenues to distinguish directional reasoning would make the work more robust.

\textbf{Model benchmarking and fine-tuning.} We benchmark only three models and explore only three models for fine-tuning. While the proprietary models selected are some of the current front-runners, we acknowledge a wider benchmark could support the work. Similarly, exploring more models for fine-tuning could also support the work. The performance of current models, both proprietary and fine-tuned, suggest that this space of automating the classification of reasoning patterns can be improved.

\bibliography{motivationdetection}

\newpage

\appendix

\section{Data Annotation}
\label{appx:annotationdeetails}

Below we outline the process of creating the schema, exploration into disagreement on Q9, and attributes of the dataset.

\subsection{Schema}
\label{appx:schema}

When beginning the annotation task, the annotators were provided with the following statement to provide context about the project:

\begin{quote}
Motivated reasoning refers to the idea that an individual’s motivations may affect their processing of new information, which can lead to different outcomes. Within the field of motivated reasoning, we consider two main dimensions: ``accuracy'', or an individual processing information without any predispositions, and ``directional'', or processing in such a way to reach a particular conclusion. While ``accuracy'' is more abstract, ``directional'' is thought to have 3 main contributors. Confirmation bias refers to the tendency of individuals to seek out information that confirms their prior beliefs on a given topic. Prior attitude effect refers to a perception of weakness of arguments distant from their prior beliefs. Disconfirmation bias refers to reviewing dissonant information with greater scrutiny and by counter-arguing these points. 

In this task, you will read conversations from Reddit r/ChangeMyView between several individuals. For each individual, you will label each complete response in the conversation (denoted by a cell in a spreadsheet) with either having (or not having) a given trait. Such traits are provided in the spreadsheet.

\end{quote}

The final labeling schema was the following, where a comment refers to the current response in the conversation being evaluated:

\begin{itemize}
    \item Q1: Does this comment point to prior comments in support of their view selectively (e.g., Person 1 discusses points A, B, and C; Person 2 follows up on point B only)?
    \item Q2: Does this comment bring in outside sources (such as URLs)?
    \item Q3: Does this comment bring in sources that support only one side of a claim?
    \item Q4: Are multiple sides of an argument brought into the comment (e.g., at least one point that leans towards support and at least one point that leans towards against)?
    \item Q5: If multiple sides of a claim are brought in, does the author connect these ideas?
    \item Q6: If multiple sides of a claim are brought in, are both sides discussed in such a way that one side is not elevated or dismissed more than the other (e.g., similar number of sources brought in, similar amount of text devoted to each)?
    \item Q7: Does this comment ignore the conversation (e.g., interjecting unrelated information, discussing another topic entirely, etc.)?
    \item Q8: Is this comment ``long'' (more than a sentence or two)?
    \item Q9: Does this comment argue against / scrutinize previous comments in an attempt to reject them (potentially with a negative tone)?
    \item Q10: Does this comment follow up with prior comments, asking for more information or clarifying?
\end{itemize}

\subsection{Expanded Annotation Explanation}
\label{appx:expandedannotation}

Four annotators were enlisted to label each attribute for 1001 conversation data points, where one data point is one piece of text in the discussion (e.g., if replies A, B, C exist in the conversation, each is a data point). The annotators consisted of two graduate computer science students and two political science undergraduate students, all briefed about the field of motivated reasoning. Annotators met weekly to discuss questions or confusing language in order to update the annotation schema iteratively. After finalizing the coding schema, a fifth Master's computer science student was briefed and joined the annotations. Annotations were completed in batches, and batches were comprised of either 3, 4, or 5 annotators. All 5 annotators completed 3 calibration batches to confirm annotator agreement before breaking into smaller groups for further annotation. When 4 annotators annotated a dataset, 3 were randomly selected when ties needed to be resolved (e.g., 2 annotators report 0 and 2 annotators report 1). This was only for one dataset and there were only 68 ties total, making up less than 10\% of that particular dataset.

\subsection{Annotator Interviews and Coding Patterns}
\label{appx:annotatorpatterns}

\begin{figure}
    \centering
    \includegraphics[width=0.8\linewidth]{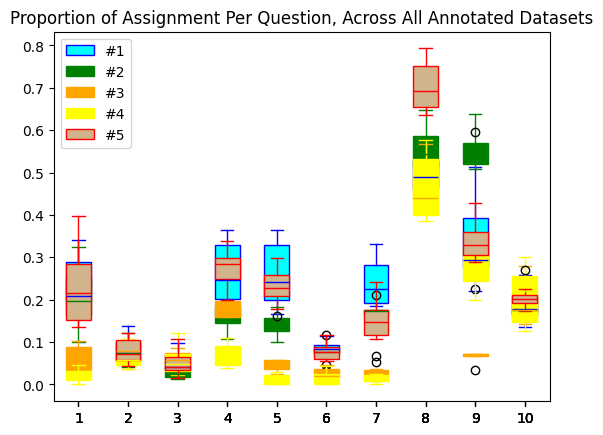}
    \caption{Proportion of Assignment of 1 Per Question By Annotator, Across All Datasets Annotated.}
    \label{fig:annotationrates}
\end{figure}

After annotations were complete, additional analysis was conducted to understand the disagreement with Q9. Analysis per annotator revealed that certain annotators marked items, particularly Q9, as being present at different rates across the datasets, with annotator \#2 indicating this trait occurred often, and annotator \#3 indicating it rarely occurred (Figure \ref{fig:annotationrates}). This prompted annotator interviews to occur between the first author and both annotators. The interviews confirmed these patterns, as \#2 felt labeling for Q9 was very easy and occurred in every conversation, and \#3 felt labeling for Q9 was very challenging and was not always present. Both annotators commented on the potential role of topics in annotation, noting more controversial or political topics may make it easier to determine when Q9 appears.

Based on this feedback, the first author of this work went back and labeled the original ``Change My View'' statements into different categories, including items that appeared more personal, more political, etc. Based on these categorizations, agreement was recomputed to determine whether this perceived trend was accurate. The results are shown in Table \ref{tab:topics}. Notably, the majority of questions are stable under different topics, suggesting the robustness of the annotation schema. Regarding Q9, the topics of society, politics, and technology have the lowest Gwet AC-1 measures, which runs counter to this perceived ease by the annotators. One potential explanation for this is the potential polarity of items that could be ``personal'' to specific people, such as the phrase ``I do not believe photography takes a lot of skill'', which might attract people who consider themselves photographers and feel strongly about the conversation. This supports the notion that motivated reasoning can occur in any topic or medium, and does not have to be constrained to those deemed more political or polarizing.

\begin{table*}[ht]
\centering
\begin{tabular}{|l|l|l|l|l|l|l|l|l|l|l|} \hline
\textbf{``Personal''} & \textbf{``Society''} & \textbf{``Media''} & \textbf{``Politics''} & \textbf{``Technology''} & \textbf{``Religion''} & \textbf{``Science''} & \textbf{``Semantics''}   \\ \hline
0.721      & 0.61      & 0.8     & 0.664      & 0.698        & 0.689      & 0.601     & 0.734         \\ \hline
0.98       & 0.96      & 0.829   & 0.974      & 1.0          & 0.971      & 0.956     & 0.989         \\ \hline
0.977      & 0.944     & 0.891   & 0.93       & 1.0          & 0.971      & 0.916     & 0.973         \\ \hline
0.633      & 0.62      & 0.687   & 0.63       & 0.696        & 0.447      & 0.753     & 0.83          \\ \hline
0.686      & 0.663     & 0.75    & 0.684      & 0.723        & 0.606      & 0.757     & 0.882         \\ \hline
0.868      & 0.897     & 0.92    & 0.879      & 0.915        & 0.737      & 0.911     & 0.989         \\ \hline
0.764      & 0.738     & 0.727   & 0.827      & 0.76         & 0.794      & 0.663     & 0.709         \\ \hline
0.666      & 0.747     & 0.567   & 0.689      & 0.795        & 0.728      & 0.716     & 0.758         \\ \hline
0.591      & 0.298     & 0.529   & 0.404      & 0.323        & 0.575      & 0.446     & 0.487         \\ \hline
0.85       & 0.905     & 0.893   & 0.874      & 0.938        & 0.775      & 0.913     & 0.813         \\ \hline \hline
N=32       & N=20      & N=4     & N=21       & N=6          & N=3        & N=7       & N=4           \\ \hline
\end{tabular}
\caption{Table of Agreement By Topic.}
\label{tab:topics}
\end{table*}

\subsection{Dataset Attributes}
\label{appx:datasetattributes}

Regarding the amount of success / no success labels in our dataset, we find 66 data points that were part of successful threads, making up 6.59\% of our dataset. While this number is relatively small, we note that it is proportionally higher than the original dataset (1.21\%) \cite{Tan_Niculae_Danescu-Niculescu-Mizil_Lee_2016} despite success playing no role in conversation selection.

\begin{figure}
    \centering
    \includegraphics[width=0.95\linewidth]{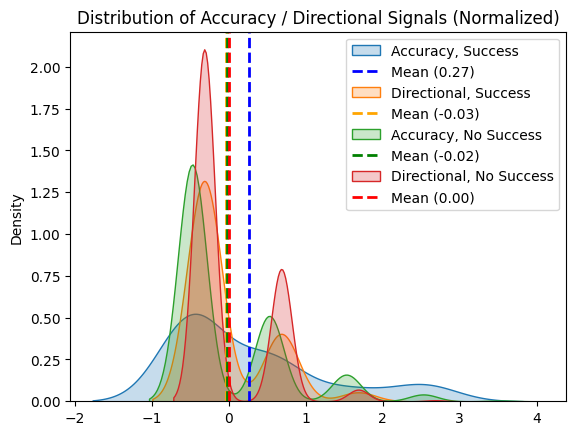}
    \caption{Distribution of Accuracy and Directional Signals Under Success / Lack of Success Conditions, Normalizing Directional and Accuracy Distributions. We find a strong indication of accuracy signal being larger when successes occur.}
    \label{fig:normalized_suc}
\end{figure}

Examination of the annotations revealed that accuracy signals were significantly higher across the whole dataset (p \textless 0.0001; accuracy mean = 0.475; directional mean = 0.318). We rerun the analysis of the signals after normalizing the accuracy and directional signals (p = 0.9999) on the success / no success criteria. We find the results of the main paper still hold, where the accuracy signal under success conditions significantly differs from both accuracy signals under lack of succcess and directional signals under succeess (p \textless 0.01, 0.05 respectively). See Figure \ref{fig:normalized_suc}.

\section{Fine-Tune Model Training and Ablations}
\label{appx:finetune}

In conjunction with benchmarking proprietary models, we also fine-tune open-source models. Fine-tuning is the process of adapting a generic model for a specific use case, such as the annotation of the attributes discussed here. We fully discuss the different models and methods explored here.

\subsection{Train, Validation, and Test Partitioning}

For partitioning the dataset into train, validation, and test, we quarantine full conversations in order to ensure no leakage of any part of the test set to the train or validation sets. We also check to make sure the test set is still reflective of the distribution of total positives when constructing this partition. Table \ref{tab:percentones} shows the breakdown of positive accounts across the full dataset and each partition.

\begin{table*}[ht]
    \centering
    \begin{tabular}{|l|l|l|l|l|} \hline
        \textbf{Question} & \textbf{Overall Percentage} & \textbf{Train Percentage} & \textbf{Validation Percentage} & \textbf{Test Percentage}\\ \hline
        1 & 0.0829 & 0.079 & 0.112 & 0.082 \\ \hline
        2 & 0.0689 & 0.069 & 0.082 & 0.055 \\ \hline
        3 & 0.041 & 0.043 & 0.051 & 0.0182 \\ \hline
        4 & 0.145 & 0.146 & 0.133 & 0.145 \\ \hline
        5 & 0.087 & 0.095 & 0.061 & 0.055 \\ \hline
        6 & 0.022 & 0.02 & 0.031 & 0.027\\ \hline
        7 & 0.06 & 0.054 & 0.092 & 0.073 \\ \hline
        8 & 0.531 & 0.53 & 0.541 & 0.536 \\ \hline
        9 & 0.257 & 0.261 & 0.306 & 0.182 \\ \hline
        10 & 0.193 & 0.193 & 0.153 & 0.227 \\ \hline
    \end{tabular}
    \caption{Percentage of Positive Class in Whole Dataset and Training / Validation / Testing Partitions.}
    \label{tab:percentones}
\end{table*}

\subsection{DistilBERT Training}
\label{appx:distilberttraining}
We fine-tune DistilBERT \cite{Sanh_Debut_Chaumond_Wolf_2020} for our classification task as done in prior works for natural language property extraction \cite{Qiu_Zhao_Li_Lu_Peng_Gao_Zhu_2022}. We consider both fully retraining the model for each question and training a multihead DistilBERT to answer all questions. For retraining distinct models, we fully train 7 models, combining questions 2 and 3 and 4, 5, and 6 into two models. This is done because the answers for question 3 rely on question 2 being true, and questions 5 and 6 rely on question 4 being true (see Appendix \ref{sec:distilbertvariant} for more details).

\subsubsection{DistilBERT Variants}
\label{sec:distilbertvariant}
For validating the DistilBERT design, we conducted tests against the additional variations on the validation set:

\begin{itemize}
    \item Full DistilBERT: fully retraining DistilBERT on 7 distinct models. Questions (2, 3) and (4, 5, 6) were trained together because of their co-dependence (e.g., if 4 is 0, 5 and 6 should automatically be 0 because they depend on 4 being 1).
    \item Full DistilBERT, Oversampled: oversampled at 3x for every minority data point if 3x the original minority class would not go over 50\%, otherwise it was not resampled.
    \item Head DistilBERT: training distinct heads on DistilBERT for all 10 questions.
    \item Head DistilBERT, Oversampled: oversampled at 3x for every minority data point if 3x the original minority class would not go over 50\%, otherwise it was not resampled.
    \item Head DistilBERT, Oversampled 2: oversampled randomly from minority data points until it reached 3x the original number if 3x the original minority class would not go over 50\%, otherwise it was only randomly resampled to 50\%.
\end{itemize}

Table \ref{tab:distilbertablations} shows the aggregated results across all 10 questions for AUROC, AUPRC, F1, Precision, and Recall. For F1, Precision, and Recall, we optimize the thresholds on a per-question basis and then calculate those metrics at the optimal threshold, which maximizes F1. 

\begin{table*}[ht]
    \centering
    \begin{tabular}{|p{0.35\linewidth}|p{0.1\linewidth}|p{0.1\linewidth}|p{0.1\linewidth}|p{0.1\linewidth}|p{0.1\linewidth}|} \hline
    \textbf{Model Type} & \textbf{Average AUROC} & \textbf{Average AUPRC} & \textbf{Average F1, Maximized} & \textbf{Average Precision, on Maximized F1} & \textbf{Average Recall, on Maximized F1} \\ \hline

    Full DistilBERT & 0.798 & 0.574 & 0.619 & \textbf{0.725} & 0.641 \\ \hline
    Full DistilBERT, Oversampled & 0.81 & 0.505 & 0.607 & 0.575 & 0.725 \\ \hline
    Head DistilBERT & 0.837 & 0.509 & 0.596 & 0.611 & 0.666 \\ \hline
    Head DistilBERT, Oversampled & 0.83 & 0.532 & 0.605  & 0.613 & 0.711 \\ \hline
    Head DistilBERT, Oversampled 2 & 0.814 & 0.503 & 0.571 & 0.555 & 0.671 \\ \hline
    \end{tabular}
    \caption{DistilBERT Ablations, Oversampling and Architecture}
    \label{tab:distilbertablations}
\end{table*}

In addition, we also did a parameter sweep across the following parameters:

\begin{itemize}
    \item Learning rate: 1e-5, 3e-5, or 5e-5
    \item Focal gamma: 0.0, 1.0, 1.5, 2.0
    \item Positive weight multiplier: 0.5, 1.0, 2.0
\end{itemize}

Overall, we found the DistilBERT variants were not as competitive as the Llama variants, and as such are not presented as a final contribution.


\subsection{Qwen Variants}
\label{sec:qwenvariant}
We additionally fine-tune Qwen3-8B \cite{qwen3technicalreport} for predicting these attributes. Qwen has been used in prior motivation work \cite{Pate_Proma_He_Druckman_Molden_Ghoshal_Hoque_2026} and work in human-likeness \cite{Proma_Pate_Druckman_Ghoshal_He_Hoque_2026}. For fine-tuning Qwen, we consider several variations on the logit-based model: 

\begin{itemize}
    \item LoRA: applying LoRA to Qwen training.
    \item LoRA + Oversampled: applying LoRA to Qwen training on oversampled training set, oversampled at 3x for every minority data point if 3x the original minority class would not go over 50\%, otherwise it was not resampled.
    \item LoRA + Oversampled + Soft-maxing ``yes'' and ``no'': we add additional instructions to the prompt to only respond either ``yes'' or ``no''. We then take both the yes logit and the no logit and take the soft-max of the two and use the adjusted ``yes'' value.
    \item LoRA + Oversampled + Prompting ``yes'' and ``no'': we add additional instructions to the prompt to only respond either ``yes'' or ``no'' but take the sigmoid of the ``yes'' logit only.
    \item LoRA + Oversampled + Prompting ``yes'' and ``no'' + K-Folds Validation: we add additional instructions to the prompt to only respond either ``yes'' or ``no'' but take the sigmoid of the ``yes'' logit only. Rather than using the true validation set as the validation stand in during training, we conduct 5 rounds of K-Folds validation derived entirely from the training set and then evaluate on the real validation set.
\end{itemize}

Table \ref{tab:qwenlogitablations} shows the results of the various Qwen methods on the logit-based approach. We find that adding prompting for ``yes'' and ``no'' but sigmoiding the ``yes'' logit is the best approach. We additionally note only slight reductions in performance when the validation set is left out and replaced with K-Folds validation, supporting the robustness of the model. Here we show the results from the final fold.

\begin{table*}[h]
    \centering
    \begin{tabular}{|p{0.35\linewidth}|p{0.1\linewidth}|p{0.1\linewidth}|p{0.1\linewidth}|p{0.1\linewidth}|p{0.1\linewidth}|} \hline
    \textbf{Model Type} & \textbf{Average AUROC} & \textbf{Average AUPRC} & \textbf{Average F1, Maximized} & \textbf{Average Precision, on Maximized F1} & \textbf{Average Recall, on Maximized F1} \\ \hline

    Qwen LoRA & 0.85 	& 0.572 	& 0.642 &	 0.66 	& 0.721  \\ \hline
    Qwen LoRA + Oversampling &0.842 	& 0.586 &	 0.635 &	 \textbf{0.715}& 	 0.668  \\ \hline
    Qwen LoRA + Oversampling + Soft-maxing ``yes'' and ``no'' & 0.848 &	 0.58 	& 0.628 	& 0.652 &	 0.665  \\ \hline
    Qwen LoRA + Oversampling + Prompting ``yes'' and ``no'' & 0.852 	& 0.623 	 &0.683 & 0.684 	& 0.734  \\ \hline
    Qwen LoRA + Oversampling + Prompting ``yes'' and ``no'' 5th K-Fold Validation & 0.822 &	 0.58 &	 0.621 	 &0.596 &	 0.683  \\ \hline
    
    \end{tabular}
    
    \caption{Qwen Logit Ablations, Oversampling and Architecture}
    \label{tab:qwenlogitablations}
    
\end{table*}

We additionally took a more traditional prompting setup, more similar to our off-the-shelf models. For validating the Qwen design, we conducted tests against the additional variations on the validation set:

\begin{itemize}
    \item Qwen: Qwen alone as benchmark.
    \item LoRA: applying LoRA to Qwen training.
    \item LoRA + Oversampled: applying LoRA to Qwen training on oversampled training set, oversampled at 3x for every minority data point if 3x the original minority class would not go over 50\%, otherwise it was not resampled.
    \item LoRA + Oversampled + Individual: applying LoRA to 7 distinct models for Qwen training on oversampled training set, oversampled at 3x for every minority data point if 3x the original minority class would not go over 50\%, otherwise it was not resampled. Questions (2, 3) and (4, 5, 6) were trained together because of their co-dependence (e.g., if 4 is 0, 5 and 6 should automatically be 0 because they depend on 4 being 1).
\end{itemize}

Overall, we found the Qwen model generally under performed the Llama model, which led to further exploration of Llama only.



\begin{table*}[ht]
    \centering
    \begin{tabular}{|p{0.35\linewidth}|p{0.1\linewidth}|p{0.1\linewidth}|p{0.1\linewidth}|p{0.1\linewidth}|p{0.1\linewidth}|} \hline
    \textbf{Model Type} & \textbf{Average AUROC} & \textbf{Average AUPRC} & \textbf{Average F1, Maximized} & \textbf{Average Precision, on Maximized F1} & \textbf{Average Recall, on Maximized F1} \\ \hline

    Qwen & 0.654 & 0.322 & 0.388 & 0.329 & \textbf{0.784} \\ \hline
    Qwen LoRA & 0.734 & 0.425 & 0.455 & 0.428 & 0.601  \\ \hline
    Qwen LoRA + Oversampling & 0.747 & 0.486 & 0.501 & 0.469 & 0.709  \\ \hline
    Individual Qwen LoRA + Oversampling &  0.708 & 0.395 & 0.429 & 0.365 & 0.77\\  \hline

    
    \end{tabular}
    \caption{Qwen Prompting for Confidence Ablations, Oversampling and Architecture}
    \label{tab:qwenablations}
    
\end{table*}

\subsection{Llama Variants}
\label{appx:llamavariants}

\subsubsection{Model Exploration}

For fine-tuning Llama, we consider several variations (see Table \ref{tab:llamaablationsoa} for results):

\begin{itemize}
    \item Llama LoRA, Classifier Head: fine-tuning with LoRA directly from the classification head on Llama.
    \item Llama LoRA with Oversampled Data, Classifier Head: fine-tuning with LoRA directly from the classification head on Llama, using the 3x oversampled data per question if 3x the positive class did not exceed 50\%.
    \item Llama LoRA with Logits and Prompting (``Ours'').
    \item Llama LoRA with Oversampled Data, Logits and Prompting: Our approach on the oversampled data.
\end{itemize}

\begin{table*}[ht]
    \centering
    \begin{tabular}{|p{0.35\linewidth}|p{0.1\linewidth}|p{0.1\linewidth}|p{0.1\linewidth}|p{0.1\linewidth}|p{0.1\linewidth}|} \hline
    \textbf{Model Type} & \textbf{Average AUROC} & \textbf{Average AUPRC} & \textbf{Average F1, Maximized} & \textbf{Average Precision, on Maximized F1} & \textbf{Average Recall, on Maximized F1} \\ \hline

    Llama LoRA, Classifier Head & 0.86 & 0.59 & 0.642 & 0.617 & 0.695  \\ \hline
    Llama LoRA + Oversampling, Classifier Head & 0.84 & 0.569 & 0.658 & \textbf{0.726} & 0.644  \\ \hline
    Llama, Logits and Prompting & 0.722 &    0.329  & 0.433 &  0.359  & 0.595 \\ \hline
    Llama LoRA with Oversampled Data, Logits and Prompting &0.873 	& 0.578 	& 0.658 &	 0.596 	& 0.773 \\ \hline
    Llama LoRA with Logits and Prompting, Full Logit Space & 0.133  &  0.095 &  0.249 &  0.158  & 0.933 \\ \hline
    \end{tabular}
    \caption{Llama Ablations, Oversampling and Architecture}
    \label{tab:llamaablationsoa}
\end{table*}



\subsubsection{Model Ablations}

After determining the Llama LoRA fine-tuning using the yes / no logits was the optimal model, we then further conducted ablations on the data presentation and parameters. First, when Redditor's directly copy and paste text from prior comments, it's denoted with ``>'' character. We remove those characters from the current response in the event this causes a learned association between ``>'' and questions that refer to prior comments. Second, while indicators of ``CMV'' abbreviations were removed from the current text (to prevent learned associations of questions referring to prior comments being 0 with this text pattern), they remained in the parent text. We removed those ``CMV'' indicators from the parents as well. We also compare the results of providing the full conversation path with only giving the direct prior comment. We also experimented with seed manipulations. Finally, given the amount of no-signal items in the dataset, we removed all no-signal items from training (data points where at least one question was ``1''). We also repeated this excluding Q8 from this criteria (``Ours (Training Subset)'' in the main paper). See Table \ref{tab:fullllamaablationset}.

\begin{table*}[ht]
\centering
\begin{tabular}{|l|l|l|l|l|l|} \hline
\textbf{Condition} & \textbf{AUROC}  & \textbf{AUPRC}  & \textbf{Maximized F1}     & \textbf{Precision} & \textbf{Recall}   \\ \hline
Remove ``>'' & 0.859 & 0.614 & 0.683 & 0.661 & 0.745 \\ \hline 
Remove ``CMV'' & 0.892 & 0.647 & 0.69  & 0.726 & 0.723 \\ \hline
Full Context & 0.866 & 0.598 & 0.647 & 0.656 & 0.683 \\ \hline
Seed 0 & 0.867 	& 0.632 	& 0.666 &	 0.693 &	 0.725 \\ \hline
Seed 1 & 0.867 	& 0.603 	& 0.66 &	 0.704 	& 0.715 \\ \hline
Removal of Total Zero Signals & 0.857  &  0.589  & 0.64  &  0.674 &  0.657 \\ \hline
Removal of Total Zero Signals, Q8 Excluded & 0.861  &  0.57   & 0.624 &  0.595  & 0.749 \\ \hline
\end{tabular}
\caption{Llama Ablations}
\label{tab:fullllamaablationset}
\end{table*}

\section{Off-The-Shelf Model Ablations}
\label{appx:offthehself}

\subsection{Full Context vs. Immediate Context}
\label{appx:contextvariation}

As noted in the main paper, we explored whether providing the full context to the model improved performance over only providing immediate context (the direct comment it's replying to). We ran this ablation with GPT-6.1 Terra only. We find that performance is stronger on the majority of questions under the immediate context condition, with the delta of immediate context - full context shown in Table \ref{tab:gptcontextdiff}. As such, we standardized all labeling to provide only the immediate context for all models.

\begin{table*}[ht]
\centering
\begin{tabular}{|l|l|l|l|l|l|} \hline
\textbf{Q} & \textbf{AUROC} & \textbf{AUPRC}  & \textbf{F1}    & \textbf{Recall} & \textbf{Precision}   \\ \hline
Q1 & 0.393 & 0.063  & 0.078  & 0.125  & -0.091  \\ \hline
Q2 & 0.0   & 0.0    & 0.0    & 0.0    & 0.0   \\ \hline
Q3 & 0.217 & -0.098 & 0.064  & 0.089  & 0.0  \\ \hline
Q4 & 0.323 & -0.103 & -0.034 & 0.0    & -0.231  \\ \hline
Q5 & 0.381 & -0.311 & -0.1   & -0.167 & 0.0 \\ \hline
Q6 & 0.648 & -0.085 & 0.02   & 0.0    & 0.333 \\ \hline
Q7 & 0.242 & -0.242 & -0.045 & -0.187 & 0.111 \\ \hline
Q8 & 0.055 & 0.061  & 0.016  & 0.052  & -0.019 \\ \hline
Q9 & 0.153 & 0.016  & -0.007 & -0.034 & 0.1 \\ \hline
Q10 & 0.168 & 0.082  & -0.011 & 0.118  & -0.2 \\ \hline
\end{tabular}
\caption{Difference in GPT-6.1 Terra Performance Under Content Amount Ablation.}
\label{tab:gptcontextdiff}
\end{table*}

\subsection{All Questions vs. Individual Questions}
\label{appx:questionvariation}

We also explored whether asking the model all questions to label at once or asking the model to label one question at a time had an impact on performance. We ran the ablation with Claude 5.5 Sonnet only. We find that performance does not necessarily improve with asking questions individually, with the delta of all questions - each question individually shown in Table \ref{tab:claudeqdiff}. As such, we standardized all labeling to provide all 10 questions at once for off-the-shelf models.

\begin{table*}[ht]
\centering
\begin{tabular}{|l|l|l|l|l|l|} \hline
\textbf{Q} & \textbf{AUROC}  & \textbf{AUPRC}  & \textbf{Maximized F1}     & \textbf{Recall} & \textbf{Precision}   \\ \hline
1 & 0.019  & -0.096 & 0.0    & 0.0    & 0.0       \\ \hline
2 & 0.0    & 0.0    & 0.0    & 0.0    & 0.0    \\ \hline
3 & 0.016  & 0.21   & 0.125  & 0.545  & -0.4   \\ \hline
4 & 0.0    & -0.04  & -0.05  & -0.212 & 0.231  \\ \hline
5 & 0.012  & 0.225  & 0.255  & 0.533  & -0.333  \\ \hline
6 & 0.105  & 0.095  & 0.036  & 0.25   & -0.333  \\ \hline
7 & -0.092 & 0.038  & 0.063  & 0.122  & -0.333 \\ \hline
8 & 0.004  & 0.005  & 0.009  & 0.018  & 0.0 \\ \hline
9 & -0.034 & 0.004  & -0.009 & -0.114 & 0.233 \\ \hline
10 & 0.006  & 0.022  & 0.013  & -0.018 & 0.067   \\ \hline
\end{tabular}
\caption{Difference in Claude 5.5 Sonnet Performance Under Question Amount Ablation.}
\label{tab:claudeqdiff}
\end{table*}

\subsection{Full Off-The-Shelf Results}
Tables \ref{tab:gptrocs}, \ref{tab:clauderocs}, and \ref{tab:jevrocs} show the results on the validation set for our benchmarked models. Tables \ref{tab:gpttestfull}, \ref{tab:claudetestfull}, and \ref{tab:jevtestfull} show the results on the test set for our benchmarked models. Tables \ref{tab:oursrocs} and \ref{tab:ourssubsetrocs} show the results of our models on the validation set.  Tables \ref{tab:ourstestfull} and \ref{tab:ourssubsettestfull} show the results of our models on the test set. 

\begin{table*}[ht]
\centering
\begin{tabular}{|l|l|l|l|l|l|} \hline
\textbf{Q}    & \textbf{AUROC} & \textbf{AUPRC} & \textbf{F1}    & \textbf{Precision} & \textbf{Recall} \\ \hline
Q1  & 0.908 & 0.577 & 0.593 & 0.5   & 0.727 \\ \hline
Q2 & 1.0   & 1.0   & 1.0   & 1.0   & 1.0   \\ \hline
Q3 & 0.986 & 0.671 & 0.833 & 0.714 & 1.0   \\ \hline
Q4 & 0.776 & 0.35  & 0.419 & 0.3   & 0.692 \\ \hline
Q5 & 0.881 & 0.189 & 0.4   & 0.333 & 0.5   \\ \hline
Q6 & 0.802 & 0.069 & 0.174 & 0.1   & 0.667 \\ \hline
Q7 & 0.742 & 0.258 & 0.455 & 0.385 & 0.556 \\ \hline
Q8 & 0.981 & 0.987 & 0.942 & 0.961 & 0.925 \\ \hline
Q9 & 0.755 & 0.619 & 0.596 & 0.438 & 0.933 \\ \hline
Q10 & 0.979 & 0.892 & 0.8   & 0.8   & 0.8   \\ \hline
\end{tabular}
\caption{GPT-6.1 Terra AUROC, AUPRC, F1, Precision, and Recall for Individual Questions, Validation Set}
\label{tab:gptrocs}
\end{table*}

\begin{table*}[ht]
\centering
\begin{tabular}{|l|l|l|l|l|} \hline
\textbf{Q}    & \textbf{F1}    & \textbf{Precision} & \textbf{Recall} & \textbf{Accuracy} \\ \hline
Q1 & $0.301 \pm 0.002$ & $0.237 \pm 0.002$ & $0.445 \pm 0.003$ & $0.837 \pm 0.001$ \\ \hline
Q2 & $0.915 \pm 0.002$ & $0.856 \pm 0.003$ & $0.999 \pm 0.001$ & $0.991 \pm 0.0$   \\ \hline
Q3 & $0.461 \pm 0.005$ & $0.334 \pm 0.004$ & $0.865 \pm 0.007$ & $0.964 \pm 0.0$   \\ \hline
Q4 & $0.46 \pm 0.002$  & $0.371 \pm 0.002$ & $0.625 \pm 0.002$ & $0.791 \pm 0.001$ \\ \hline
Q5 & $0.312 \pm 0.004$ & $0.33 \pm 0.004$  & $0.332 \pm 0.004$ & $0.927 \pm 0.0$   \\ \hline
Q6 & $0.086 \pm 0.002$ &$ 0.052 \pm 0.001$ & $0.316 \pm 0.006$ & $0.818 \pm 0.001$ \\ \hline
Q7 & $0.389 \pm 0.003$ & $0.293 \pm 0.00$2 & $0.623 \pm 0.004$ & $0.863 \pm 0.001$ \\ \hline
Q8 & $0.881 \pm 0.001$ & $0.882 \pm 0.001 $& $0.882 \pm 0.001$ & $0.873 \pm 0.001$ \\ \hline
Q9 & $0.429 \pm 0.001$ & $0.275 \pm 0.001$ & 1.0     & $0.519 \pm 0.001$ \\ \hline
Q10 & $0.787 \pm 0.001$ & $0.825 \pm 0.002$ & $0.758 \pm 0.002$ & $0.909 \pm 0.001$ \\ \hline
Average & $0.502 \pm 0.002$ & $0.446 \pm 0.002$ & $0.685 \pm 0.002$ & $0.849 \pm 0.001$ \\  \hline
\end{tabular}
\caption{GPT-6.1 Terra F1, Precision, Recall, and Accuracy for Individual Questions, Test Set}
\label{tab:gpttestfull}
\end{table*}

\begin{table*}[ht]
\centering
\begin{tabular}{|l|l|l|l|l|l|} \hline
\textbf{Q }   & \textbf{AUROC} & \textbf{AUPRC} & \textbf{F1}    & \textbf{Precision} & \textbf{Recall}\\ \hline
Q1   & 0.853 	& 0.418 &	 0.48 	& 0.429 &	 0.545  \\ \hline
Q2   & 1.0   & 1.0   & 1.0   & 1.0       & 1.0    \\ \hline
Q3   & 0.994 &	 0.893 	& 0.833 	& 0.714 & 1.0    \\ \hline
Q4 & 0.807 &	 0.44 	& 0.431 	& 0.289 	& 0.846  \\ \hline
Q5   & 0.85 &	 0.59 &	 0.667 	& 1.0 	& 0.5    \\ \hline
Q6   & 0.856 &	 0.453 	& 0.5 	& 1.0 	& 0.333  \\ \hline
Q7   & 0.709 &	 0.256 	& 0.455 &	 0.385 	& 0.556 \\ \hline
Q8   & 0.976 &	 0.981 	& 0.929 &	 0.881 &	 0.981 \\ \hline
Q9   & 0.779 &	 0.634 	& 0.597 	& 0.541 &	 0.667   \\ \hline
Q10  & 0.978 	& 0.894 	& 0.824 	& 0.737 	& 0.933 \\ \hline
\end{tabular}
\caption{Claude 5.5 Sonnet AUROC, AUPRC, F1, Precision, and Recall for Individual Questions, Validation Set}
\label{tab:clauderocs}
\end{table*}

\begin{table*}[ht]
\centering
\begin{tabular}{|l|l|l|l|l|} \hline
\textbf{Q }   & \textbf{F1}    & \textbf{Precision} & \textbf{Recall} & \textbf{Accuracy} \\ \hline
Q1 & $0.386 \pm 0.003$ & $0.362 \pm 0.003$ & $0.443 \pm 0.003$ &$ 0.891 \pm 0.001$ \\ \hline
Q2 & $0.915 \pm 0.002$ & $0.856 \pm 0.003$ & $0.999 \pm 0.001$ & $0.991 \pm 0.0$   \\ \hline
Q3 & $0.461 \pm 0.005$ & $0.334 \pm 0.004$ & $0.865 \pm 0.007 $& $0.964 \pm 0.0$   \\ \hline
Q4 & $0.478 \pm 0.002$ & $0.343 \pm 0.002$ &$ 0.813 \pm 0.002$ & $0.745 \pm 0.001$ \\ \hline
Q5 & $0.438 \pm 0.004$ & $0.427 \pm 0.004$ & $0.497 \pm 0.005$ & $0.936 \pm 0.0$   \\ \hline
Q6 & $0.0$    & 0.0      & 0.0      & $0.964 \pm 0.0$   \\ \hline
Q7 & $0.327 \pm 0.002$ & $0.214 \pm 0.002$ & $0.749 \pm 0.003$ & $0.782 \pm 0.001$ \\ \hline
Q8 & $0.869 \pm 0.001$ & $0.792 \pm 0.001$ & $0.966 \pm 0.0$   & $0.845 \pm 0.001$ \\ \hline
Q9 & $0.562 \pm 0.002$ & $0.456 \pm 0.002$ & $0.75 \pm 0.002 $ & $0.791 \pm 0.001$ \\ \hline
Q10 & $0.818 \pm 0.001$ & $0.741 \pm 0.002$ & $0.92 \pm 0.001$  & $0.909 \pm 0.001$ \\ \hline
Average & $0.525 \pm 0.002$ & $0.452 \pm 0.002$ & $0.7 \pm 0.002$   & 0$.882 \pm 0.001$ \\ \hline
\end{tabular}
\caption{Claude 5.5 Sonnet F1, Precision, Recall and Accuracy for Individual Questions, Test Set}
\label{tab:claudetestfull}
\end{table*}

\begin{table*}[ht]
\centering
\begin{tabular}{|l|l|l|l|l|l|} \hline
\textbf{Q}    & \textbf{AUROC} & \textbf{AUPRC} & \textbf{F1}    & \textbf{Precision} & \textbf{Recall}\\ \hline
Q1   & 0.742 & 0.291 & 0.56  & 0.5       & 0.636  \\ \hline
Q2   & 0.999 & 0.985 & 0.941 & 0.889     & 1.0    \\ \hline
Q3   & 0.984 & 0.875 & 0.889 & 1.0       & 0.8    \\ \hline
Q4 & 0.771 & 0.397 & 0.438 & 0.368     & 0.538  \\ \hline
Q5   & 0.808 & 0.157 & 0.333 & 0.208     & 0.833  \\ \hline
Q6   & 0.696 & 0.365 & 0.5   & 1.0       & 0.333  \\ \hline
Q7   & 0.7   & 0.369 & 0.364 & 0.308     & 0.444  \\ \hline
Q8   & 0.99  & 0.992 & 0.962 & 0.98      & 0.943  \\ \hline
Q9   & 0.824 & 0.732 & 0.687 & 0.622     & 0.767  \\ \hline
Q10  & 0.944 & 0.815 & 0.759 & 0.786     & 0.733  \\ \hline
\end{tabular}
\caption{Jev AUROC, AUPRC, F1, Precision, and Recall for Individual Questions, Validation Set}
\label{tab:jevrocs}
\end{table*}

\begin{table*}[ht]
\centering
\begin{tabular}{|l|l|l|l|l|} \hline
\textbf{Q}    & \textbf{F1}    & \textbf{Precision} & \textbf{Recall} & \textbf{Accuracy} \\ \hline
Q1 & $0.444 \pm 0.003$ & $0.386 \pm 0.003$ & $0.556 \pm 0.003$ & $0.891 \pm 0.001$ \\ \hline
Q2 & $0.735 \pm 0.003$ & $0.599 \pm 0.003$ & $0.999 \pm 0.001$ & $0.964 \pm 0.0$   \\ \hline
Q3 & $0.334 \pm 0.006$ & $0.317 \pm 0.006$ & $0.429 \pm 0.008$ & $0.973 \pm 0.0$   \\ \hline
Q4 & $0.431 \pm 0.002$ & $0.439 \pm 0.002$ & $0.438 \pm 0.003$ & $0.837 \pm 0.001$ \\ \hline
Q5 & $0.299 \pm 0.002$ & $0.199 \pm 0.00$2 & $0.667 \pm 0.004$ & $0.836 \pm 0.001$ \\ \hline
Q6 & 0.0      & 0.0     & 0.0    & $0.973 \pm 0.0 $  \\ \hline
Q7 & $0.287 \pm 0.002$ & $0.182 \pm 0.001$ & $0.749 \pm 0.003$ & $0.737 \pm 0.001$ \\ \hline 
Q8 & $0.904 \pm 0.001$ & $0.929 \pm 0.001$ & $0.882 \pm 0.001 $& $0.9 \pm 0.001$   \\ \hline
Q9 & $0.569 \pm 0.002$ & $0.446 \pm 0.002$ & $0.801 \pm 0.002 $& $0.783 \pm 0.001 $\\ \hline
Q10 & $0.745 \pm 0.001$ & $0.781 \pm 0.002$ & $0.72 \pm 0.002$  & $0.891 \pm 0.001$ \\ \hline
Average & $0.475 \pm 0.002$ & $0.428 \pm 0.002$ & $0.624 \pm 0.002$ & $0.878 \pm 0.001$ \\ \hline
\end{tabular}
\caption{Jev-1.14.0 F1, Precision, Recall and Accuracy for Individual Questions, Test Set}
\label{tab:jevtestfull}
\end{table*}

\begin{table*}[ht]
\centering
\begin{tabular}{|l|l|l|l|l|l|} \hline
\textbf{Q}    & \textbf{AUROC} & \textbf{AUPRC} & \textbf{F1}    & \textbf{Precision} & \textbf{Recall} \\ \hline
Q1   & 0.878 & 0.631 & 0.621 & 0.5       & 0.818  \\ \hline
Q2   & 1.0   & 1.0   & 1.0   & 1.0       & 1.0    \\ \hline
Q3   & 0.991 & 0.835 & 0.833 & 0.714     & 1.0    \\ \hline
Q4   & 0.848 & 0.547 & 0.6   & 0.529     & 0.692  \\ \hline
Q5   & 0.868 & 0.513 & 0.533 & 0.444     & 0.667  \\ \hline
Q6   & 0.772 & 0.29  & 0.667 & 0.667     & 0.667  \\ \hline
Q7   & 0.836 & 0.305 & 0.444 & 0.444     & 0.444  \\ \hline
Q8   & 0.99  & 0.991 & 0.963 & 0.945     & 0.981  \\ \hline
Q9   & 0.755 & 0.642 & 0.597 & 0.541     & 0.667  \\ \hline
Q10  & 0.962 & 0.721 & 0.824 & 0.737     & 0.933 \\ \hline
\end{tabular}
\caption{Ours AUROC, AUPRC, F1, Precision, and Recall for Individual Questions, Validation Set}
\label{tab:oursrocs}
\end{table*}

\begin{table*}[ht]
\centering
\begin{tabular}{|l|l|l|l|l|} \hline
\textbf{Q}    & \textbf{F1}    & \textbf{Precision} & \textbf{Recall} & \textbf{Accuracy} \\ \hline
Q1 & $0.29 \pm 0.002$  & $0.224 \pm 0.002$ & $0.447 \pm 0.003$ & $0.828 \pm 0.001$ \\ \hline
Q2 & $0.46 \pm 0.005$  & $0.868 \pm 0.007$ & $0.332 \pm 0.004$ & $0.964 \pm 0.0 $  \\ \hline
Q3 & 0.0      & 0.0     & 0.0  & $0.973 \pm 0.0$   \\ \hline
Q4 & $0.583 \pm 0.002$ & $0.557 \pm 0.002$ & $0.627 \pm 0.002$ & $0.873 \pm 0.001$ \\ \hline
Q5 & $0.287 \pm 0.003$ & $0.283 \pm 0.004$ & $0.33 \pm 0.004$  & $0.918 \pm 0.001$ \\ \hline
Q6 & $0.399 \pm 0.007$ & $0.624 \pm 0.009$ & $0.316 \pm 0.006$ &$ 0.982 \pm 0.0$   \\ \hline
Q7 & $0.303 \pm 0.003$ & $0.272 \pm 0.003$ & $0.373 \pm 0.004$ & $0.882 \pm 0.001 $\\ \hline
Q8 & $0.918 \pm 0.001$ & $0.89 \pm 0.001$  & $0.949 \pm 0.001$ & $0.909 \pm 0.001$ \\ \hline
Q9 & $0.435 \pm 0.002 $& $0.32 \pm 0.00$1  & $0.701 \pm 0.002$ & $0.674 \pm 0.001$ \\ \hline
Q10 & $0.836 \pm 0.001$ & $0.839 \pm 0.001$ & $0.839 \pm 0.001 $& $0.927 \pm 0.0$   \\ \hline
Average & $0.451 \pm 0.002$ & $0.488 \pm 0.002$ & $0.491 \pm 0.002$ & $0.893 \pm 0.001$ \\ \hline
\end{tabular}
\caption{Ours F1, Precision, Recall and Accuracy for Individual Questions, Test Set}
\label{tab:ourstestfull}
\end{table*}

\begin{table*}[ht]
\centering
\begin{tabular}{|l|l|l|l|l|l|} \hline
\textbf{Q}    & \textbf{AUROC} & \textbf{AUPRC} & \textbf{F1}    & \textbf{Precision} & \textbf{Recall} \\ \hline
Q1 & 0.791 	& 0.648 &	 0.7 	& 0.778 	& 0.636 \\ \hline
Q2 & 0.999 	& 0.985 &	 0.941 	& 0.889 	& 1.0 \\ \hline
Q3 & 0.956 &	 0.599 &	 0.6 &	 0.6 &	 0.6 \\ \hline
Q4 & 0.794 &	 0.391 	& 0.465 &	 0.333 	& 0.769 \\ \hline
Q5 & 0.886 &	 0.262 	& 0.455 &	 0.312 &	 0.833 \\ \hline
Q6 & 0.679 &	 0.064 &	 0.211 	& 0.125 &	 0.667 \\ \hline
Q7 & 0.805 	& 0.282 	& 0.429 &	 0.6 &	 0.333 \\ \hline
Q8 & 0.993 &	 0.994 &	 0.972 &	0.963 	& 0.981 \\ \hline
Q9 & 0.736 &	 0.558 	& 0.6 &	 0.48 &	 0.8 \\ \hline
Q10 & 0.973 	& 0.912 &	 0.867 &	 0.867 	& 0.867 \\ \hline
\end{tabular}
\caption{Ours (Training Subset) AUROC, AUPRC, F1, Precision, and Recall for Individual Questions, Validation Set}
\label{tab:ourssubsetrocs}
\end{table*}

\begin{table*}[ht]
\centering
\begin{tabular}{|l|l|l|l|l|} \hline
\textbf{Q}    & \textbf{F1}    & \textbf{Precision} & \textbf{Recall} & \textbf{Accuracy} \\ \hline
Q1 & $0.574 \pm 0.003$ &	 $0.627 \pm 0.004$ 	& $0.555 \pm 0.003$ &	 $0.937 \pm 0.0$ \\ \hline
Q2 & $0.847 \pm 0.002$ &	 $0.751 \pm 0.003$ 	& $0.999 \pm 0.001$ 	& $0.982 \pm 0.0$ \\ \hline
Q3 & $0.404 \pm 0.007$ 	& $0.435 \pm 0.008$ &	 $0.435 \pm 0.008$ &	 $0.982 \pm 0.0$ \\ \hline
Q4 & $0.459 \pm 0.002$ 	& $0.371 \pm 0.002$ &	 $0.625 \pm 0.002$ &	 $0.791 \pm 0.001$ \\ \hline
Q5 & $0.19 \pm 0.002 $	& $0.141 \pm 0.002$ &	 $0.33 \pm 0.004$ &	 $0.854 \pm 0.001$ \\ \hline
Q6 & $0.123 \pm 0.002$ 	& $0.082 \pm 0.002$ 	& $0.316 \pm 0.006$ &	 $0.882 \pm 0.001$ \\ \hline
Q7 & $0.154 \pm 0.003$ 	& $0.245 \pm 0.005$ &	 $0.124 \pm 0.002$ 	& $0.909 \pm 0.001$ \\ \hline
Q8 & $0.915 \pm 0.001$ 	& $0.916 \pm 0.001$ &	 $0.915 \pm 0.001$ &	 $0.909 \pm 0.001$ \\ \hline
Q9 & $0.475 \pm 0.001$ &	 $0.342 \pm 0.001$ 	& $0.799 \pm 0.002$ 	& $0.682 \pm 0.001$ \\ \hline
Q10 & $0.854 \pm 0.001$ & $0.874 \pm 0.001$ 	& $0.839 \pm 0.001$ &	 $0.936 \pm 0.0$ \\ \hline
Average & $0.499 \pm 0.002$ 	 &$0.478 \pm 0.002$ 	& $0.594 \pm 0.002$ &	 $0.886 \pm 0.001$ \\ \hline
\end{tabular}
\caption{Ours (Training Subset) F1, Precision, Recall and Accuracy for Individual Questions, Test Set}
\label{tab:ourssubsettestfull}
\end{table*}

\section{Proprietary Models}
\subsection{Parameters}
\label{appx:params}

For GPT6.1-Terra, we use a thinking level of ``low'' and max\_completion\_tokens of 5000. For Claude 5.5 Sonnet, we use the default variable thinking level and max\_tokens of 5000. All other parameters are their defaults. 

\subsection{Additional Model Benchmarking Metrics}
\label{appx:benchmarking}
Tables \ref{tab:0.5baseline} and \ref{tab:testseteven} show the results without choosing thresholds that optimize F1, but maintaining 0.5 for all question and all models on the validation and test sets respectively. All models are hurt by removing this maximization method, but our models still perform competitively.

\begin{table*}[ht]
\centering
\begin{tabular}{|l|l|l|l|l|l|}  \hline
\textbf{Model}             & \textbf{AUROC} & \textbf{AUPRC} & \textbf{F1}    & \textbf{Precision} & \textbf{Recall} \\ \hline
GPT-6.1 Terra         & 0.881 	&  0.561 &  0.484 	&  0.533 & 	 0.67 \\ \hline
Claude 5.5 Sonnet & 0.889 & 0.637 & 0.49  & 0.662     & 0.467 \\ \hline
Jev-1.14.0               & 0.846 & 0.598 & 0.508 & 0.452     & \textbf{0.776} \\ \hline 
Ours              & \textbf{0.89}  & \textbf{0.648} & 0.545 & \textbf{0.753}     & 0.582 \\ \hline
Ours (Training Subset) & 0.861 & 	 0.57 	& \textbf{0.565} 	& 0.633 &	 0.661 \\ \hline
\end{tabular}
\caption{Aggregate Results at 0.5 Threshold for All Models, Validation Set}
\label{tab:0.5baseline}
\end{table*}

\begin{table*}[]
    \centering
    \begin{tabular}{|c|c|c|c|c|} \hline
      \textbf{Model}  & \textbf{F1} & \textbf{Precision} & \textbf{Recall} & \textbf{Accuracy}\\ \hline
      GPT-6.1 Terra &  $0.41 \pm 0.002$ 	&  $0.359 \pm 0.002$ 	&  \underline{$0.634 \pm 0.002$} 	&  $0.84 \pm 0.001$ \\ \hline
      Claude 5.5 Sonnet & \underline{$0.447 \pm 0.002$} &	 $\textbf{0.557} \pm 0.002$ 	& $0.486 \pm 0.002$ 	& \underline{$0.888 \pm 0.001$} \\ \hline
      Jev-1.14.0 & $0.443 \pm 0.002$ &	 $0.39 \pm 0.002$ &	 $\textbf{0.717} \pm 0.002$ &	 $0.777 \pm 0.001$ \\ \hline
      Ours & $0.435 \pm 0.002 $&	 $0.445 \pm 0.002$ &	 $0.452 \pm 0.002$ &	 $\textbf{0.91} \pm 0.0 $\\ \hline
      Ours (Training Subset) & $\textbf{0.502} \pm 0.002$ &	 \underline{$0.467 \pm 0.002$} &	 $0.607 \pm 0.002 $	& $0.884 \pm 0.001$ \\ \hline
    \end{tabular}
    \caption{Average F1, Precision, Recall, and Accuracy on Test Set, 0.5 Thresholds.}
    \label{tab:testseteven}
\end{table*}

Table \ref{tab:thinkingablations} shows the result of the thinking ablations on the proprietary models. We find that ``low'' reasoning provides the best outcomes for both GPT-6.1 Terra and Claude 5.5 Sonnet for F1. We use the ``low'' setting for GPT-6.1 Terra and the ``dynamic'' setting for Claude 5.5 Sonnet in the main paper given our fine-tuned models do not utilize reasoning capabilities. Performance could potentially improve for Claude 5.5 Sonnet on the test set if ``low'' reasoning is used, though that is not explored in this work.


\begin{table*}[ht]
\centering
\begin{tabular}{|l|l|l|l|l|l|l|l|}  \hline
\textbf{Model}         & \textbf{Thinking}  & \textbf{Threshold}  & \textbf{AUROC} & \textbf{AUPRC} & \textbf{F1}    & \textbf{Precision} & \textbf{Recall} \\ \hline
GPT-6.1 Terra   & High  & Maximized & 0.853 &	 0.531 &	 0.603 	& 0.511 	& 0.874\\ \hline
GPT-6.1 Terra   & High  & 0.5 & 0.853 	& 0.531 &	 0.469 &	 0.501 &	 0.665\\ \hline
Claude 5.5 Sonnet   & Low  & Maximized & 0.878 &	 0.663 &	 0.702 &	 0.698 	 &0.755\\ \hline
Claude 5.5 Sonnet   & Low  & 0.5 & 0.878 &	 0.663 	 &0.59 &	 0.712 &	 0.567\\ \hline
Claude 5.5 Sonnet   & High  & Maximized & 0.876 &	 0.68 	& 0.685 	& 0.632 	& 0.778\\ \hline
Claude 5.5 Sonnet   & High  & 0.5 & 0.876 &	 0.68 &	 0.583 	& 0.7 &	 0.552 \\ \hline
\end{tabular}
\caption{Aggregate Results for Thinking Manipulation Ablations}
\label{tab:thinkingablations}
\end{table*}

\end{document}